\documentclass[notitlepage,english,aps,floats,onecolumn,showpacs,nofootinbib,floatfix]{revtex4-2}
\usepackage{pslatex}
\usepackage[T1]{fontenc}
\usepackage[latin1]{inputenc}
\usepackage{graphicx}
\usepackage{epsfig}
\usepackage{longtable}
\usepackage{float}
\usepackage{calc}
\usepackage{ifthen}
\usepackage{amsmath}
\usepackage{hyperref}
\usepackage{amssymb}

\usepackage{color}

{
{
{
\newcommand{\bea}{\begin{eqnarray}}
\newcommand{\eea}{\end{eqnarray}}

\newcommand{\nc}{\newcommand}
\nc{\renc}{\renewcommand}
\nc{\eqs}[2]{\mbox{Eqs.~(\ref{#1},\,\ref{#2})}}
\nc{\eq}[1]{\mbox{Eq.~(\ref{#1})}}
\nc{\figs}[2]{\mbox{Figs.~(\ref{#1},\,\ref{#2})}}
\nc{\fig}[1]{\mbox{Fig~.(\ref{#1})}}
\nc{\be}[1]{\begin{equation} \mbox{$\label{#1}$}}
\nc{\ee}{\vspace{0.1cm}\end{equation}}

\newcommand{\bean}{\begin{eqnarray*}}
\newcommand{\eean}{\end{eqnarray*}}

\def\GeV{{\rm \ GeV}}

 \def\gae{\; ^{>}_{\sim} \;}

\begin{document}

\title{The Scalar Spectral Index of Standard Model Higgs Inflation }

\author{John McDonald }
\email{j.mcdonald@lancaster.ac.uk;  jmcdonald61.jm@gmail.com}
\affiliation{Physics,  
Lancaster University, Lancaster LA1 4YB, UK}

\begin{abstract} 

    We consider whether Higgs Inflation based on the unmodified Standard Model (SM) can be consistent with a significant increase of the observed value of scalar spectral index $n_{s}$. The Higgs scalar potential is known to be sufficiently stable to support inflation when the t-quark mass is at least 2$\sigma$ below its central value based on the t-quark pole mass from cross-section measurements or when the strong coupling constant is at least 3$\sigma$ above its central value. Here we consider how the quantum corrections to the Higgs potential affect the value of $n_{s}$. 
We show that, for renormalisation in the Jordan frame, the value of $n_{s}$ is significantly below the classical Higgs Inflation value, $n_{s} = 0.966$, 
unless the t-quark mass is at least 3$\sigma$ below its central value or the strong coupling constant is at least 4$\sigma$ above its central value, in which case $n_{s}$ approaches the classical value. For renormalisation in the Einstein frame, the value of $n_{s}$ is essentially unchanged from the classical value when the potential is sufficiently stable to support inflation. Therefore a significant increase of the observed $n_{s}$ from the Planck 2018 value, as suggested by recent CMB and BAO observations as well as by early dark energy resolutions of the Hubble tension, would strongly disfavour unmodified Standard Model Higgs Inflation and suggest the existence of new particles in the 1-10 TeV mass range in order to stabilise the Higgs potential at a larger $n_{s}$.

\end{abstract} 
 
\maketitle

\section{Introduction} 

Higgs Inflation \cite{bs} proposes that the inflaton is the Standard Model (SM) Higgs boson. As such, it is a strongly motivated theory based on known particle physics. To achieve the flat potential required for inflation, the model non-minimally couples the Higgs boson to the Ricci scalar \cite{bs, salopek}. When considered classically, the resulting potential is ideal for inflation and predicts a value for the scalar spectral index $n_s \approx 0.9662$\footnote{This value, which is calculated numerically from the complete potential and takes into account the finite inflaton field at the end of inflation, is slightly larger than the conventional approximate solution, $n_{s} = 1- 2/N_{*} = 0.965$. This assumes $N_{*} = 57$ for the Planck pivot wavenumber, $k_{*} = 0.05 \, {\rm Mpc}^{-1}$.}. This is in excellent agreement with the CMB result from Planck assuming the $\Lambda$CDM model, $n_{s} = 0.965 \pm 0.004$ \cite{planck}. However, the Planck value of $n_s$ has been challenged by recent developments.  Combination of CMB data from ACT DR6, SPT-3G D1 and Planck (the CMB-SPA data set) plus DESI DR2 BAO data gives a new determination, $n_s = 0.9726 \pm 0.0028$ \cite{spa}, which has a mean value that is 
2.3$\sigma$ larger than the classical Higgs Inflation prediction. This assumes $\Lambda$CDM, which may require modification if the $H_{0}$ tension is not due to unknown systematic error{\footnote{It is yet to be established that the Hubble tension is real; for recent developments, see \cite{freed}.}. However, early dark energy solutions to the $H_{0}$ tension typically result in even larger values of $n_{s}$ for given CMB data, with  $n_{s} \approx 0.980$ or more \cite{taka,giare,ede}. In both cases, Higgs Inflation is disfavoured unless $n_{s}$ can be substantially increased from its classical value. 

Once quantum corrections are included, the Higgs potential of unmodified SM Higgs Inflation is not sufficiently stable to support inflation unless the t-quark mass is small or the strong coupling constant is large. If we assume the t-quark mass estimate with the largest experimental error, corresponding to the pole mass from cross-section measurements, then it is possible to achieve Higgs Inflation if the t-quark mass is more than 2$\sigma$ below its central value \cite{quiros}. As we will confirm, it also possible to achieve inflation if $\alpha_{s}(m_{Z})$ is at least 3.5$\,\sigma$ above its central value. This then raises the question of how the quantum corrections affect the prediction for $n_{s}$ compared to its classical value. Given the low likelihood of the small t-quark mass or large strong coupling necessary to achieve inflation, a significant decrease or lack of increase in the predicted value of $n_{s}$, when combined with a significant increase in its observed value, would effectively exclude unmodified SM Higgs Inflation. This would in turn support the existence of additional particles in the 1-10 TeV range that can stabilise the Higgs potential \cite{vlf1,jact}.

\section{Higgs Inflation} 

The model has the Jordan frame action 
\be{e1}      S = \int d^{4} x \sqrt{-g} \left[ \left(M_{Pl}^{2} + \xi \phi^{2} \right) \frac{R}{2}   - \frac{1}{2} \partial_{\mu} \phi \partial^{\mu} \phi  - V(\phi) + \hat{ {\cal L} } \right]  ~,\ee
where $\phi$ is the Higgs boson inflaton and $\hat{{\cal L}} $ is the Lagrangian of the SM excluding the Higgs boson kinetic and potential terms. To analyse inflation, the action is transformed to the Einstein frame via a conformal transformation $\tilde{g}_{\mu \nu} = \Omega^{2} g_{\mu\nu}$, where 
\be{e2} \Omega^{2} = \left(1 + \frac{\xi \phi^{2}}{M_{Pl}^{2}} \right)   ~.\ee 
The Einstein frame action is then 
\be{e4}  S = \int d^{4} x \sqrt{-\tilde{g}} \left[ \frac{M_{Pl}^{2}}{2} \tilde{R} -\frac{1}{2 \Omega^{2}} \left(1 + \frac{6 \xi^{2} \phi^{2} }{\Omega^{2} M_{Pl}^{2}} \right) \partial_{\mu} \phi \partial^{\mu} \phi 
 - V_{E}(\phi) + \frac{ \hat{\cal{L}}}{\Omega^{4}}  \right]   ~,\ee
where $V_{E}(\phi) = V(\phi)/\Omega^{4}$ is the Higgs potential in the Einstein frame. The conformal factor $\Omega^2$ flattens the potential once $\phi \gae M_{Pl}/\sqrt{\xi}$. 

The predictions of Higgs Inflation strongly depend upon the frame in which the theory is renormalised i.e. the frame in which the cut-off is a field-independent constant; the Einstein frame (also known as Prescription I) or the Jordan frame (also known as Prescription II) \cite{presc1,presc2}. Inflation models with Einstein frame renormalisation and Jordan frame renormalisation should be considered to be fundamentally different versions of Higgs Inflation, with different UV completions and predictions \cite{presc1,presc2,uvframe}.

In the following we will consider renormalisation in both the Jordan frame and the Einstein frame. Our analysis follows that we previously used in \cite{vlf1}.

\section{Renormalisation in the Jordan frame} 

As in \cite{vlf1}, we use the 3-loop ${\rm \overline{MS}}$ RG equations for the SM given in \cite{butt}, modified to take into account the Higgs propagator suppression $s(t)$ due to the kinetic term mixing of the physical Higgs boson with the graviton in the presence of a background $\phi$. We include the $s(t)$ factors at 1-loop given in \cite{star,corr1} and at 2-loop given in \cite{wilczek}. 

We use the 2026 PDG release values of the t-quark mass, 
$m_{t} = 172.1 \pm 0.6 \GeV$ for the pole mass \cite{pdg1}.  For the strong coupling, $\alpha_{s}$, we use the PDG 2026 world average at $\mu = m_{Z}$, $\alpha_{s}(m_{Z}) = 0.1180 \pm 0.0009$.  

We use the relation between the t-quark mass and the $\overline{{\rm MS}}$ t-quark coupling at $\mu = m_{t}$ given in \cite{butt}, 
\be{r1} y_{t} = 0.93690 + 0.00556 \left(m_{t} - 173.34 \GeV\right)  ~.\ee 
We also use the relation between $g_{3}(m_{t})$ and $\alpha_{s}(m_{Z})$ \cite{butt} 
\be{r1a}  g_{3}(m_{t}) = 1.1666 + 0.00314 \frac{\alpha_{s}(m_{Z} - 0.1184)}{0.0007} - 0.00046 \left(\frac{m_{t}}{\GeV} - 173.34\right)   ~\ee  

For SM inputs other than the t-quark mass and strong coupling, to which the Higgs potential is less sensitive, we adopt the central values at the -2$\sigma$ value for $m_{t}$ ($170.9 \GeV$),  using the formulae given in \cite{butt}: 
$g = 0.64779$, $g' = 0.35830$ and $\lambda_{h} = 0.12604$.

The non-minimal coupling $\xi$ at $\mu = m_{t}$ was adjusted to reproduce the observed curvature power spectrum.  Instantaneous reheating was assumed, as is expected in Higgs Inflation \cite{hbb}, in which case the Planck pivot scale is at $N_{*} \approx 57$ \cite{vlf1}.

\subsection{The 1-loop Coleman-Weinberg correction} 

To calculate the quantum corrected Higgs potential, we run the couplings up to a renormalisation scale $\mu$ and then add the 1-loop CW correction. In general, the
${\rm \overline{MS}}$ scheme SM 1-loop CW potential is given by \cite{sher}
\be{e6} \Delta V_{1-loop} = \sum_{i} \;\frac{C_{i} M_{i}^{4}}{64 \pi^{2}} \left[\ln\left(\frac{M_{i}^{2}}{\mu^{2}}\right) - K_{i}\right]   ~,\ee
where $M_{i}$ the mass in the renormalisation frame and $(C_{i}, K_{i})  = (3, 3/2)$ for the Goldstone bosons, (6, 5/6) for the $W$ bosons, (3, 5/6) for the $Z$ boson, and (-12, 3/2) for the t-quark. We sum over the 3 Goldstone bosons, 2 $W$ bosons and all $t$-quark colours. 
We do not include the physical SM Higgs boson as its contribution is suppressed by the non-minimal coupling propagator suppression once $\phi > M_{Pl}/\xi$. The particle masses are $M_{i} = M_{J,\,i}$ in the Jordan frame and $M_{J,\,i}/\Omega$ in the Einstein frame. 
Once transformed to the Einstein frame, the final 1-loop potential is of the form
\be{e8} V_{E}(\phi) = \frac{V(\phi)}{\Omega^{4}}  + \sum_{i} \frac{C_{i}\; M_{J,\,i}^{4}}{16 \pi^{2} \Omega^{4}} \left[ \ln \left(\frac{M_{J,\,i}^{2}(\phi)}{\mu_{c}^{2} \Omega^{2 \alpha} }\right) - K_{i} \right]  ~,\ee
where $\alpha = 1$ for Einstein frame renormalisation and $\alpha = 0$ for Jordan frame renormalisation. 
In the case of Einstein frame renormalisation, $\alpha = 1$, the Einstein frame mass terms are suppressed by $\Omega$, which means that at $\phi > M_{Pl}/\sqrt{\xi}$ the 1-loop CW correction quickly becomes independent of $\phi$.

\section{Results} 

\subsection{Jordan frame renormalisation} 

We first consider the case where the potential is stabilised by a low value of $m_t$. In Table 1 we show the values of $n_{s}$ and $r$ as a function of $m_{t}$, expressed in terms of the number of standard deviations below its central value. All other couplings are set to their central values. We find that the value of $n_{s}$ is generally below the classical value, and becomes smaller as the value of $m_{t}$ increases towards the value at which the Higgs potential is no longer sufficiently stable to support inflation, which we find occurs for $m_{t}$ greater than -2.1$\sigma$. The value of $r$ is also generally less than its classical value. $n_s$ only approaches its classical value when $m_{t}$ is at least 
3$\sigma$ below the central value.

Since the classical value, $n_{s} = 0.9662$, is already
 -2.3$\sigma$ below the CMB-SPA $+$ DESI central value, and this value of $n_s$ requires that the t-quark mass is more than 3$\sigma$ below its central value, we conclude that unmodified SM Higgs Inflation stabilised by a low value of $m_{t}$ is inconsistent with CMB-SPA $+$ DESI.  

The decrease of $n_{s}$ as $m_{t}$ increases is easily understood. For $m_{t}$ close to the value at which inflation is not longer possible, the potential decreases faster with increasing $\phi$ due to the decrease of the Higgs coupling with renormalisation scale.  This will result in a more negative value for $V''$ and so for $\eta$, which will reduce the value of $n_{s}$.

\begin{figure}[h]
\begin{center}
\hspace*{-0.5cm}\includegraphics[trim = -3cm 0cm 0cm 0cm, clip = true, width=0.8\textwidth, angle = -0]{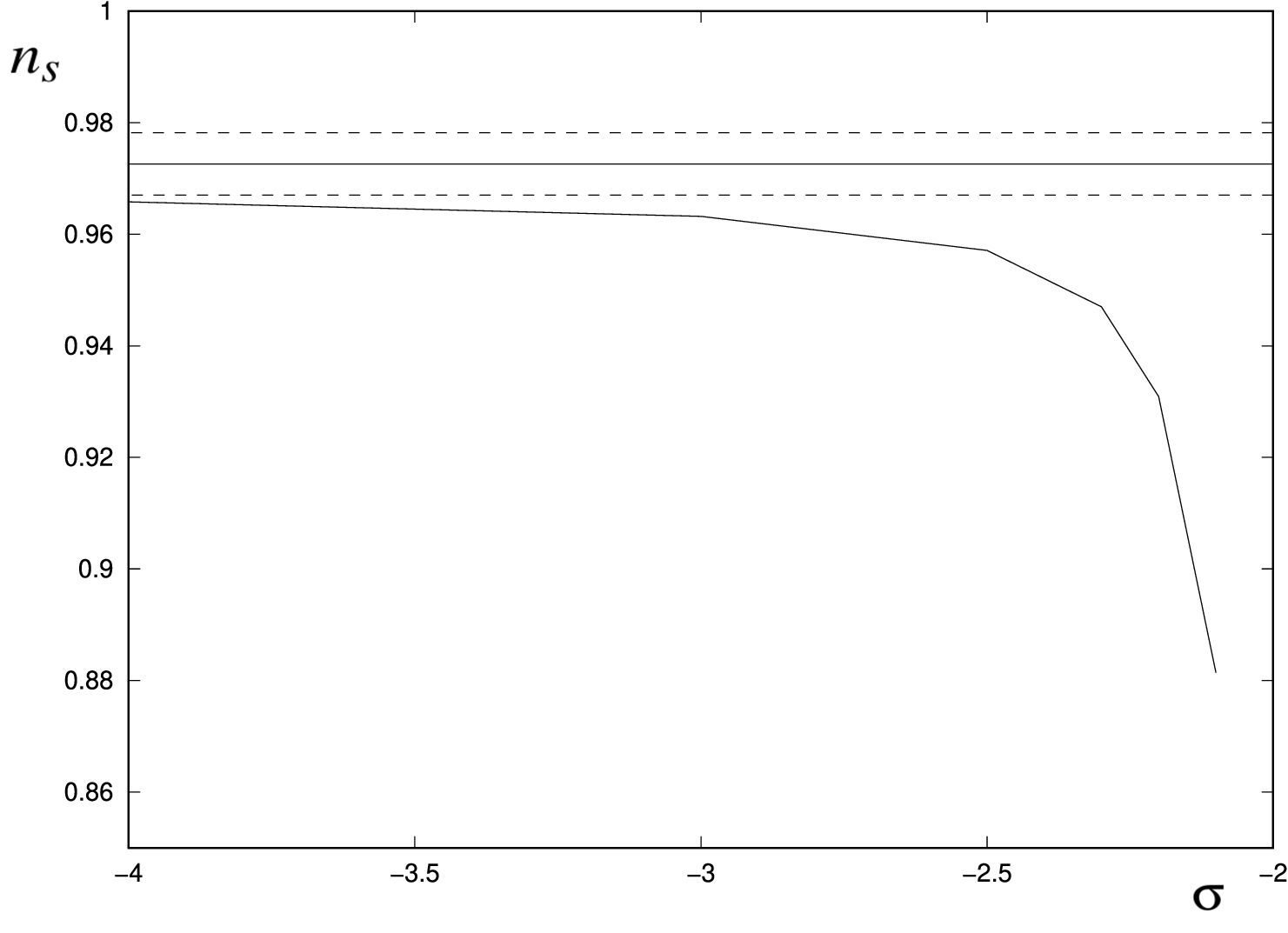}
\caption{$n_{s}$ versus the number of standard deviations of the t-quark mass from its central value. The CMB-SPA $+$ DESI central value and $\pm \, 2\sigma$ bounds are also shown.} 
\label{fig1}
\end{center}
\end{figure}

We next consider $n_{s}$ in the case where the potential is stabilised by a large value of $\alpha_{s}(m_{Z})$. In Table 2 we show results for $n_{s}$ as a function of $\alpha_{s}(m_{Z})$. All other SM couplings are set to their central values.  We find that sufficient stability requires that $\alpha_{s}(m_{Z})$ is at least 3.5$\sigma$ above its central value. The value of $n_{s}$ is again below the classical value if $\alpha_{s}(m_{Z})$ is close to the limit for which the potential is sufficiently stable to allow inflation, and approaches the classical value as $\alpha_{s}(m_{Z})$ increases to around 4$\sigma$ or more above its central value. 

We conclude that a significant increase in the observed value of $n_{s}$ from that observed by Planck would rule out unmodified SM Higgs Inflation in the case of Jordan frame renormalisation.

\begin{table}[htbp]
\begin{center}
\begin{tabular}{ |c|c|c|c|c| }
\hline
$m_{t}$ 
& $n_{s}$ 
& $r$ 
& $\xi(m_{t})/10^{3}$ 
& $V_{E,\,end}/(10^{62} \GeV^{4})$  
\\
\hline
$-2.1\sigma$ 
& 0.8814 
& $3.71 \times 10^{-5}$ 
& 11.60 
& 0.28
\\
$-2.2\sigma$ 
& 0.9309 
& $3.88 \times 10^{-4}$ 
& 4.17
& 2.70
\\
$-2.3\sigma$ 
& 0.9470
& $8.93 \times 10^{-4}$ 
& 3.15
& 6.00
\\
$-2.5\sigma$ 
& 0.9571
& $1.62 \times 10^{-3}$ 
& 2.87
& 10.50
\\
$-3.0\sigma$ 
& 0.9632
& $2.45 \times 10^{-3}$ 
& 3.16
& 15.40
\\
$-4.0\sigma$ 
& 0.9658 
& $3.00 \times 10^{-3}$ 
& 3.94
& 18.40
\\
\hline
\end{tabular}
\caption{Jordan frame renormalisation inflation observables and parameters as a function of $m_{t}$ for the unmodified Standard Model. $V_{E,\,end}$ denotes the value of the Einstein frame potential at the end of inflation. The deviation from the pole mass central value is given in terms of $\sigma$. All other couplings are at their central values.  There are no solutions for deviations less than -$2.1\sigma$.}
\end{center}
\end{table}

\begin{table}[htbp]
\begin{center}
\begin{tabular}{ |c|c|c|c|c| }
\hline
$\alpha_{s}(m_{Z})$ 
& $n_{s}$ 
& $r$ 
& $\xi(m_{t})/10^{3}$ 
& $V_{E,\,end}/(10^{62} \GeV^{4})$  
\\
\hline
$+3.5\sigma$ 
& 0.9179 
& $1.91 \times 10^{-4}$ 
& 4.77 
& 1.37
\\
$+4.0\sigma$ 
& 0.9623 
& $2.03 \times 10^{-3}$ 
& 2.23
& 13.00
\\
\hline
\end{tabular}
\caption{Jordan frame renormalisation inflation observables and parameters as a function of $\alpha_{s}(m_{Z})$ for the unmodified Standard Model. The deviation from the $\alpha_{s}(m_{Z})$ central value is given in terms of $\sigma$. All other Standard Model couplings are at their central values. There are no solutions for deviations less than 3.5$\sigma$. }
\end{center}
\end{table}

\subsection{Einstein frame renormalisation}

In this case, at $\phi > M_{Pl}/\sqrt{\xi}$, the masses of the canonical fields become independent of $\phi$. In order to calculate the potential, we run the RG equations up to an energy at which the SM RG equations are valid, $\mu_{*} = 0.1 M_{Pl}/\xi$, then use the CW potential to obtain $V_{E}(\phi)$ at $\phi > \mu_{*}$. 

The results for Einstein frame renormalisation are shown in Table 3. We find that for values of the couplings for which the potential is sufficiently stable to allow inflation, the values of the inflation model parameters are almost indistinguishable from their classical values. This is expected, as the suppression of the dependence of the logarithms in the Coleman-Weinberg potential on the Higgs field at $\phi \gae M_{Pl}\sqrt{\xi}$ means that the 1-loop correction effectively acts as a constant contribution to the Higgs self-coupling. Therefore, as long as the Higgs self-coupling is positive at the renormalisation scale $\mu_{*} = 0.1 M_{Pl}/\sqrt{\xi}$, the model will behave as Higgs Inflation with a classical $\phi^4$ potential.

\begin{table}[htbp]
\begin{center}
\begin{tabular}{ |c|c|c|c|c| }
\hline
$m_{t}$ 
& $n_{s}$ 
& $r$ 
& $\xi(m_{t})/10^{3}$ 
& $V_{E,\,end}/(10^{62} \GeV^{4})$  
\\
\hline
$-1.8\sigma$ 
& 0.9662 
& $3.27 \times 10^{-3}$ 
& 0.81
& 19.80
\\
$-2.0\sigma$ 
& 0.9662 
& $3.27 \times 10^{-3}$ 
& 1.49
& 19.80
\\
$-2.2\sigma$ 
& 0.9662
& $3.27 \times 10^{-3}$ 
& 1.90
& 19.80
\\
\hline
\end{tabular}
\caption{Einstein frame renormalisation inflation observables and parameters as a function of $m_{t}$ for the unmodified Standard Model. The deviation from the $m_{t}$ central value is given in terms of $\sigma$. All other Standard Model couplings are at their central values. There are no solutions for deviations less than -1.8$\sigma$. }
\end{center}
\end{table}

\section{Comments on Perturbative Unitarity Violation and Critical Higgs Inflation}

\subsection{Perturbative unitarity violation}

Higgs scalar scattering in the cosmological background during inflation is expected to violate unitarity at energies $E \approx \phi$, corresponding to the mass of the $W$ and $Z$ bosons during inflation, where $\phi$ is the background Higgs field during inflation \cite{hiuv,hiuv2}. If perturbative unitarity indicates true unitarity violation, then a change in the theory is necessary, characterised by the energy scale $\phi$. In this case it is possible that new physics could modify the effective potential at the scale $\phi$, in which case it is not clear if inflation would even be possible.

However, there is evidence that perturbative unitarity violation in Higgs scattering may instead indicate a breakdown of perturbation theory, with unitarity conserved non-perturbatively ('self-healing') \cite{sh0,sh1,sh2,sh3}. In this case no new physics is necessary to conserve unitarity, and since the effect of the non-renormalisable coupling on the RG equations and the effective potential is taken into account by the Higgs propagator suppression, there is no reason for the effective potential to be modified. 

\subsection{Critical Higgs Inflation} 

In our analysis we have considered conventional slow-roll inflation from a plateau potential. However, it is known that for $m_{t}$ or $\alpha_{s}(m_{Z})$ very close to the limit at which the Higgs potential is no longer able to support inflation, the potential can develop an inflection point. This can support inflection point inflation, also known as Critical Higgs Inflation \cite{bscrit, masina}. In this case, a large value of $n_{s}$ is possible. 

However, this not only requires a value of $\alpha_{s}(m_{Z})$ at least 3$\sigma$ above its central value, it also requires an improbable tuning of $m_{t}$ for a given $\alpha_{s}(m_{Z})$ in order to produce the inflection point. Therefore, in the absence of an explanation for the required tuning, Critical Higgs Inflation does not appear to be a plausible explanation for a larger observed value of $n_{s}$.

\section{Conclusions}  

We have considered whether Higgs Inflation based on the unmodified SM can be consistent with  a significant increase in the observed value of $n_{s}$ compared to that observed by Planck, as has been reported by recent CMB + BAO observations. Whilst it is possible for the potential to be sufficiently stable to allow inflation for values of $m_{t}$ that are and  not extremely unlikely (at least $-2.1\sigma$ below the central value in the case of Jordan frame renormalisation and -1.8$\sigma$ below in the case of Einstein frame renormalisation), we have confirmed that $n_{s}$ generally decreases from its classical value in the case of Jordan frame renormalisation and is essentially equal to its classical value in the case of Einstein frame renormalisation. 

We have also considered stabilising the potential via a large value for the strong coupling constant. We find that sufficient stability is obtained only is $\alpha_{s}(m_{Z})$ is at least 3.5$\sigma$ above its classical value, in which case $n_{s}$ again decreases from its classical value in the case of Jordan frame renormalisation and is essentially equal to its classical value in the case of Einstein frame renormalisation. 

We conclude that a significant increase in the observed value of $n_{s}$ from that reported by Planck would easily rule out unmodified Higgs Inflation. In particular, the value of $n_{s}$ reported by \cite{spa}, which is 2.3$\sigma$ larger than the classical value, when combined with the low likelihood of the SM couplings required to stabilise unmodified Higgs Inflation, would essentially rule out the model.  

In this case, Higgs Inflation would require particles beyond the SM to modify the quantum correction and stabilise the potential at a larger value of $n_{s}$. For example, vector quark pairs of a few TeV mass \cite{jact} can bring the value of $n_{s}$ into agreement with that reported by \cite{spa}. In this model the value of $r$ generally increases to be close to 0.01, and so it likely to be observed in future CMB polarisation experiments, in particular LiteBIRD \cite{lbird}. The large value of $r$ is likely to be a feature of all models that stabilise the Higgs potential with additional particles.

A caveat for the value of $n_{s}$ reported by \cite{spa} is that it assumes $\Lambda$CDM, which is challenged by the Hubble tension. However, early dark energy resolutions of the Hubble tension typically increase $n_{s}$ to 0.980 or larger. This would exclude unmodified SM Higgs Inflation, but Higgs Inflation with additional particles might accommodate very large values of $n_{s}$, as has been shown for the case of additional vector quark pairs in the 1-10 TeV mass range\cite{vlf1}.

\end{document}